\documentclass{iau}
\usepackage{graphicx}
\usepackage{xcolor}
\usepackage[authoryear,round]{natbib}
\setcitestyle{aysep={},yysep={,}}
\usepackage{hyperref}

\title[Ariel: the Star--Planet Connection] 
{Ariel: the Star--Planet Connection}

\author[Nicolas B.\ Cowan]   
{Nicolas B.\ Cowan$^{1,2}$\footnote{
I am the Canadian Co-PI for Ariel and a member of ESA's Ariel Science Team, but the opinions in this article are entirely mine and do not reflect the views of the Ariel Mission Consortium, the Canadian Space Agency, nor the European Space Agency.}}

\affiliation{$^1$Department of Physics, McGill University, \\ 3600 rue University, Montréal, QC, H3A 2T8, Canada\\
[\affilskip]
$^2$Department of Earth \& Planetary Sciences, McGill University, \\ 3500 rue University, Montréal, QC, H3A 0E8, Canada\\ 
[\affilskip]
email: {\tt nicolas.cowan@mcgill.ca}}

\pubyear{2026}
\volume{408}  
\pagerange{119--126}
\date{?? and in revised form ??}
\jname{Unravelling the joint lives of Stars and Exoplanets}
\editors{G.\ Buldgen,
A.\ Vidotto \&
A.\ Miglio, eds.}
\begin{document}

\maketitle

\begin{abstract}
ESA's Ariel mission will launch in 2031 to perform a survey of exoplanet atmospheres via transit, eclipse and phase-resolved spectroscopy. With a 1-meter primary mirror and multi-band optical photometry and infrared spectroscopy spanning 0.5--7.8 $\mu$m, Ariel will perform transmission and emission spectroscopy of a large number of large exoplanets. This conference proceeding is based on an invited review talk about the Ariel mission. I outline the motivation for the mission, the sorts of scientific questions we hope to answer with Ariel, ongoing work to sharpen the science, and particular challenges and opportunities related to stellar astrophysics.  
\end{abstract}

\firstsection 
\section{Population Studies of Exoplanet Atmospheres}

The vast distance separating us from exoplanets makes them hard to study in the same level of detail as Solar System worlds. The large numbers of exoplanets and their unimaginable diversity, on the other hand, allow for unprecedented investigations. Exoplanets exhibit a greater variety than Solar System worlds in just about every axis of diversity, providing more leverage to quantify population-level trends and identify underlying principles of planet formation and evolution. 
Population studies of exoplanet atmospheres have been made with the Spitzer Space Telescope \citep{cowan11,schwartz15,baxter2021,bell21,dang25}, the Hubble Space Telescope \citep{sing16,welbanks19,mansfield21} and the James Webb Space Telescope \citep{fu25,monaghan26}.  

Studies of short-period exoplanets rely on the time-variable flux \citep{charbonneau07} or Doppler shift \citep{snellen10} of the planet. In either case, the length of an observation depends on the planet's orbital velocity. A typical transit, eclipse or high-resolution sequence takes 6 hours, while full-orbit phase measurements usually take 1--3 days. There is therefore a limit to the number of transits, eclipses, or phase curves that a single telescope can observe in a given amount of time, regardless of its collecting area. The TESS mission has revealed thousands of planets transiting relatively bright stars, and there is not enough time for any one telescope to characterize them all.  This motivated \cite{cowan15} to argue for a dedicated 1-meter space telescope to perform a survey of short period giant planets so that JWST could focus on the most challenging targets. Indeed, such survey missions had already been proposed, notably NASA's Fast Infrared Exoplanet Spectroscopy Survey Explorer \citep[FINESSE;][]{swain10,swain12,deroo12,zellem18} and ESA's Exoplanet Characterisation Observatory \citep[EChO;][]{tinetti11,tinetti12,tinetti15}.
 
\section{The Ariel Mission}
The Atmospheric Remote-sensing Infrared Exoplanet Large-survey \citep[ARIEL, later re-branded Ariel;][]{tinetti16,eccleston16} grew out of the EChO concept.  Ariel was selected in March 2018 as ESA's fourth medium-class mission (M4) and adopted in November 2020. NASA, JAXA, and the CSA have since joined ESA as partners in the Ariel mission. The Ariel Consortium is led by the Co-PI Board: the overall mission PI Giovanna Tinetti (UK) and one or two Co-PIs from each participating country, depending on the magnitude of their hardware contribution to the mission. The Ariel Science Team is led by ESA's Ariel Project Scientist Theresa Lüftinger and is composed of 18 scientists tasked with selecting the target list for the mission. Ariel is scheduled to launch towards the end of 2031 for a 4 year primary mission and potential 2 year extensions.  

The spacecraft, payload, and science are described in the Ariel Definition Study Report \citep[a.k.a.\ the Red Book;][]{tinetti20}, a special issue of Experimental Astronomy,\footnote{\url{https://link.springer.com/journal/10686/volumes-and-issues/53-2}} and a forthcoming special issue of the Royal Astronomical Society's Techniques and Instruments (RASTI). 
Here I provide a brief overview to orient the interested astronomer. 
Ariel will have an off-axis, asymmetric  primary mirror with a collecting area equivalent to a 0.9~m diameter circular primary. Ariel will simultaneously acquire data in three photometric bands, VISPhot (0.5--0.6~$\mu$m), FGS1 (0.6--0.8~$\mu$m),
and FGS2 (0.8--1.1~$\mu$m), and three low-resolution
spectrographs, NIRSpec (1.10--1.95~$\mu$m, $R = 20$), AIRS Ch0
(1.93--3.90~$\mu$m, $R = 100$), and AIRS Ch1 (3.9--7.8~$\mu$m, $R = 30$). Ariel was designed from the ground-up to perform transit and eclipse spectroscopy, with 10 hour stability being a mission \emph{requirement}. The mission also has a \emph{goal} of 72 hour stability to simplify the data reduction and analysis of observations spanning an entire planetary orbit. 

Ariel is expected to perform multiple surveys at different signal-to-noise ratios (SNRs), defined based on expected spectral signatures of a cloud-free H/He atmosphere observed in transmission or emission. A Reconnaissance Survey offers modest SNR (Tier 1), Core Surveys are at higher SNR (Tier 2), while a Benchmark Survey has the highest SNR (Tier 3). The impact of spectral SNR on the precision of atmospheric parameters has been studied extensively for transmission spectra \citep{changeat20,mugnai21,radica26}, but minimally explored for emission spectra. 
The targets lists for these surveys will be finalized one year before the launch of Ariel. Equally important is deciding the mix of observations for each survey: transit, eclipse, or phase-resolved spectroscopy. 

A \emph{straw-man} schedule for Ariel's four year primary mission would include 6 months of commissioning followed by four interleaved surveys:
\begin{itemize}
\item 2-year transmission spectroscopy survey at Tier 2 SNR allowing spectral retrieval and quantifying population-level trends in atmospheric abundances and aerosols.
\item 1-year emission spectroscopy survey at Tier 1 SNR to search for trends in albedo, atmospheric heat transport, and vertical temperature structure.
\item 3-month Tier 3 survey of benchmark planets to quantify atmospheric variability.
\item 3-month Complementary Science survey, e.g., a spectroscopic survey of brown dwarfs.  
\end{itemize}   
Defining the surveys and deciding on the target lists is a work in progress involving scientists across the Ariel Consortium. 
Scientists outside the Ariel Consortium can also impact the target list: ESA will have a call for additional transiting planets to be observed as part of the main Ariel surveys, as well as a call for Complementary Science targets (anything but transiting planets). It is ultimately the responsibility of ESA's Ariel Science Team to combine the above suggestions to produce target lists for Ariel's primary surveys and complementary science. 

The original survey design for Ariel  was to explore as broad range of planetary sizes and temperatures \citep{tinetti16,tinetti20}. The launch of JWST in late 2021 and the  unprecedented quality of its exoplanet spectra have motivated an updated observational strategy for Ariel \citep{changeat25}. JWST has 40$\times$ the collecting area of Ariel, and therefore is uniquely capable of characterizing the smallest and coolest exoplanets. Indeed, a disproportionate amount of JWST time, both GO and DDT, has been devoted to studies of rocky worlds, as had been advocated long before launch \citep{deming09,cowan15,lustigyaeger19,redfield24}. More broadly, the competitive proposal system for JWST favours studies of individual planets or small groups of planets, often obtained with disparate instruments in different modes. 
Ariel, on the other hand, is perfectly suited to uniform studies of large numbers of large planets.  Recent efforts have therefore emphasized designing the Ariel surveys to quantify specific population-level trends \citep{zellem19,turrini22,swain24,cowan25,daoust25,panek26a,naqvi26}. The target selection problem then reduces to a) defining and ranking key axes of diversity (planetary mass, temperature, stellar metallicity, etc.) and b) maximizing the number of planets observed and/or the survey leverage along those axes of diversity.

A challenge with large surveys of exoplanets is that, sooner or later, one runs out of easy target, e.g., planets for which one can obtain a Tier 2 SNR transmission spectrum in only a few transits. A survey of 200 planets at a given SNR therefore takes \emph{more} than double the time of a survey of only 100 planets at the same SNR. This reality leads to two corollaries: 1) Ariel surveys should focus on classes of exoplanets that are ``easy'' to observe, like hot Jupiters, and 2) we need to confirm more easy targets, many of which remain TESS Objects of Interest, i.e., candidate planets. 
There is an accelerating effort, led by the NASA Ariel Science Center, to identify these potential Ariel targets and obtain ground based observations to vet and confirm them \citep{burt25}.

\begin{figure}[!htb]
\centering
\includegraphics[trim={0 0 0 0.3cm},clip,width=1\linewidth]{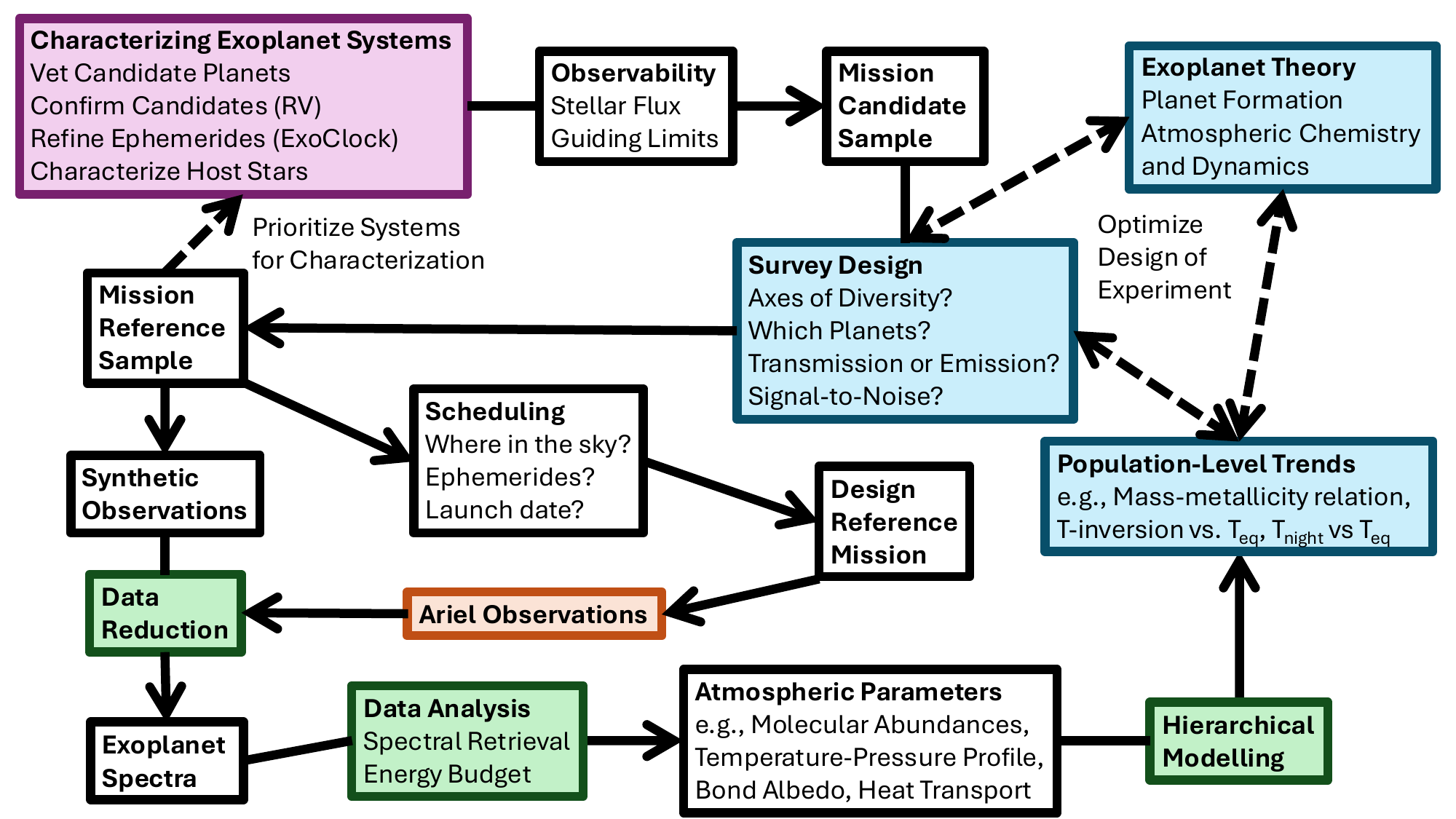}
    \caption{Science workflow for the Ariel mission, including  \textcolor{violet}{Target Characterization},  \textcolor{blue}{Survey Design}, and \textcolor{teal}{Data Utilization}. Work packages can be delineated, but they are interconnected and often feed back on other tasks. Consortium-wide coordination is therefore key to maximizing the scientific return on the Ariel mission.} 
    \label{fig:ariel_workflow}
\end{figure}

Figure \ref{fig:ariel_workflow} shows the interconnected and iterative work involved in defining the science of Ariel. Much of these efforts rely on an up-to-date Mission Candidate Sample (MCS) comprised of transiting planets with host stars bright enough for Ariel's fine guidance sensor to guide on \citep{zingales2018,edwards19,edwards22}. The MCS 
includes convenient estimates of observability, e.g., the number of transits needed to obtain Tier 2 SNR transmission spectra.\footnote{\url{https://github.com/arielmission-space/Mission_Candidate_Sample}} These estimates are made using the ArielRad instrument simulator \citep{mugnai20,mugnai25}. It is therefore straightforward to convert the MCS into a target list for an Ariel surveys of a given duration, using a given selection heuristic \citep{edwards22,cowan25,panek26a}. The Stellar Characterization Working Group\footnote{\url{https://sites.google.com/inaf.it/arielstellarcatalogue}} acquires, publishes and collates uniform stellar parameters for the MCS \citep{danielski22,brucalassi22,morello22,magrini22,dasilva24,tsantaki25,ramler26} and these updated stellar parameters are then incorporated into later versions of the MCS. In a similar vein, ExoClock\footnote{\url{https://www.exoclock.space/}} maintains the ephemerides of planets in the MCS to ensure that timed observations with Ariel would actually catch the planetary transit \citep{kokori22a,kokori22b,kokori23,kokori26}.

\section{Why Stars Matter to Ariel (and vice versa)}\label{stars_and_ariel}
Understanding exoplanet host stars is critical to the success of the Ariel mission.  Nearly all of the photons that Ariel will detect will be from stars; planetary properties will only be known \emph{relative those of their host star},  e.g., radius measured in transit, or luminosity measured in eclipse. Moreover, other planetary properties, like atmospheric abundances, are most useful when compared to those of their host star. Lastly, some planetary parameters, like age, are essentially inherited from their host star. These sorts of arguments motivate extensive efforts to uniformly characterize the host stars of potential Ariel targets \citep{danielski22}. 

In the remainder of this section I touch on other aspects of stars which will impact Ariel observations and the interpretation thereof. In each case, stellar astrophysics is a nuisance parameter in the inference of planetary parameters motivating the Ariel mission.  On the other hand, motivated stellar astronomers may find that the uniform data from Ariel surveys provide useful constraints on stellar parameters, and this improved understanding of stars would likely positively impact our planetary inferences.

Since the largest Ariel survey is expected to be transit spectroscopy, limb darkening will be an omnipresent nuisance parameter \citep{morello22}. It will be important to test, at the population level, how the choice of limb darkening parameterization impact exoplanet inferences \citep{coulombe24}.

Star spots will be a challenge whether they lie in a planet's transit chord or not. Spot crossing events can be be masked when fitting for planetary parameters, or they can be fit with additional nuisance parameters \citep{silva03,valio25}. At the population level, the inferred spot parameters should be consistent with our understanding of stellar astrophysics. Spot-crossing events spanning multiple transits can constrain star spot geometry and ultimately stellar obliquity \citep{sagynbayeva25}. Likewise, facula-crossing events can either be masked or fitted when inferring planetary parameters \citep{zaleski19,baluev21,petit24}.  

Non-occulted spots and faculae, on the other hand, induce a transit light source effect \citep[TLSE;][]{pont08,rackham18}. In addition to introducing spurious signals in transmission spectra from single transits \citep{nikolaou23}, this complicates the stacking of multiple transits \citep{thompson24,thompson26,deming25}.  Accounting for the TLSE necessarily requires accurate stellar models \citep{nemec26}.  

Stellar flares have been observed in transit host stars \citep{galletta26}, notably TRAPPIST-1 \citep{lim23,howard23,howard25,berardo26}. Flares can impact transit, eclipse or phase-resolved spectroscopy \citep{vida26}. Flares are either masked or fitted when performing exoplanet spectroscopy. In addition to being a nuisance to observing a planet's atmosphere, a star's flares may actually change its planets' atmospheric chemistry  \citep{segura10,venot16}. 

Stars exhibit rotational variability as spots and faculae rotate in and out of view. On the timescale of a transit or eclipse, rotational modulation can be safely treated as a linear slope, a simple nuisance parameter. Phase-resolved observations of exoplanets, however, are more sensitive to rotational variability of the host star; in some pathological cases the stellar rotation is the same as the planetary orbit \citep{splinter25}. Full-orbit phase measurements bracketed by eclipses provide a first-order correction for stellar rotation: the corrected stellar flux should be flat and equal during both eclipses, when the planet is hidden from view \citep{cowan12}.  
Monitoring stellar variability with simultaneous, or at least contemporaneous, optical observations can provide additional constraints on these nuisance variables and hence tighten the posteriors on planetary phase variations \citep{knutson12}. Fortunately, Ariel will provide simultaneous optical photometry for all observations. 

\section{Ariel: a Large Survey of Large Exoplanets (and their Host Stars!)}
To summarize: ESA's Ariel mission will perform a spectroscopic survey of hundreds of giant exoplanets.  In the process, Ariel will obtain uniform photometry and spectroscopy of their host stars. This survey is motivating a uniform stellar catalogue to better refine the target sample, and aid in the interpretation of Ariel spectra.   

The Ariel mission will produce a constant stream of exoplanet spectra: approximately four occultations or one phase curve per day.  Current workflow is that a competent graduate student or postdoc can publish one data set per year. This is not a scalable approach for Ariel, nor would analyzing planets one at a time address the mission's population-level questions. Solutions include using machine learning to accelerate data reduction and analysis \citep{yip22,yip23,yip25} and using artificial intelligence to help perform uniform reduction and analysis, e.g.,  the Agentic Science Toolkit for Exoplanet Research \citep[ASTER;][]{panek26b}. The large volume of uniformly obtained and reduced time-resolved Ariel spectra will provide unprecedented  opportunities to constrain detector behaviour and stellar signals via global re-analyses, ultimately illuminating the joint lives of stars and their planets.  

\section*{Acknowledgements}
I used Claude version 5.1231.0 to \LaTeX\ my references on November 9, 2026. Thanks to Billy Edwards and Gaël Buldgen for giving this document a careful read.

\end{document}